\pdfoutput=1
\PassOptionsToPackage{hyphens}{url}
\PassOptionsToPackage{T1}{fontenc}\RequirePackage[T1]{fontenc}
\PassOptionsToPackage{letterpaper}{geometry}
\documentclass{article}
\usepackage{colm2024_conference}

\makeatletter
\fancyhfoffset[L]{0pt}
\fancyhfoffset[R]{0pt}
\makeatother

\usepackage{microtype,multirow}
\usepackage{booktabs,enumitem}
\usepackage{url}
\usepackage{amsmath,amssymb}
\usepackage{caption}
\usepackage{float}
\usepackage{placeins}
\usepackage{xcolor} %
\usepackage{graphicx}
\usepackage{tikz}
\makeatletter\DeclareTextCommand{\textunderscore}{OT1}{{\fontencoding{T1}\selectfont\char95}}\makeatother
\usepackage{newunicodechar}
\newunicodechar{—}{{\fontencoding{T1}\selectfont\textemdash}}
\usepackage{hyperref} %

\expandafter\def\expandafter\UrlBreaks\expandafter{\UrlBreaks\do\-}
\usepackage{fancyhdr}
\usepackage{setspace}
\makeatletter
\providecommand{\github}{}
\providecommand{\huggingface}{}
\providecommand{\modelscope}{}
\providecommand{\ghlink}{}
\providecommand{\hflink}{}
\providecommand{\mslink}{}
\makeatother

\providecommand{\dtok}[1]{\texttt{\detokenize{#1}}}

\newcommand{\firstpagelogobox}{\includegraphics[height=5mm]{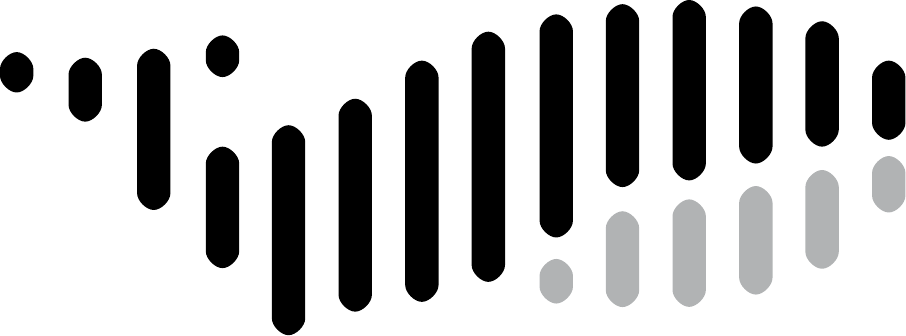}}
\definecolor{darkblue}{rgb}{0, 0, 0.5}
\hypersetup{colorlinks=true, citecolor=darkblue, linkcolor=darkblue, urlcolor=darkblue}

\title{Fish Audio Automatic Turn Detection Technical Report}
\date{} %

\author{\centering Fish Audio Team}
\makeatletter
\def\@author{\vspace{-0.4em}\centering Fish Audio Team\vspace{-0.8em}}
\makeatother

\begin{document}

\pagestyle{fancy}
\fancyhf{}
\fancyhead{}
\renewcommand{\headrulewidth}{0.8pt}
\renewcommand{\footrulewidth}{0pt}
\fancyhfoffset[L]{0pt}
\fancyhfoffset[R]{0pt}
\fancyfoot[L]{}
\fancyfoot[C]{\footnotesize \strut\thepage}

\setlength{\headheight}{30pt}
\fancypagestyle{firstpage}{%
  \fancyhf{}
  \fancyhead[L]{\raisebox{8pt}{\firstpagelogobox\hspace{6pt}\raisebox{2.8pt}{\includegraphics[height=3mm]{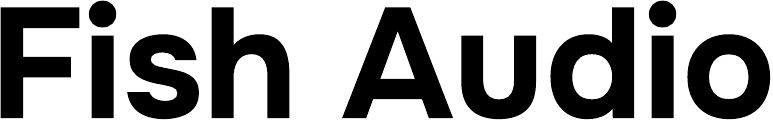}}}}
  \renewcommand{\headrulewidth}{0.6pt}
  \renewcommand{\footrulewidth}{0.6pt}
  \setlength{\headwidth}{\textwidth}
  \fancyhfoffset[L]{0pt}
  \fancyhfoffset[R]{0pt}
  \fancyfoot[L]{\footnotesize \strut\copyright\ 2026 39 AI, Inc. All rights reserved.}
  \fancyfoot[C]{}
}
\setlength{\footskip}{24pt}

\vspace*{-0.3cm}
\maketitle
\thispagestyle{firstpage}
\fancyhead[L]{}
\fancyhead[C]{}
\fancyhead[R]{}
\mbox{}
\vspace{-40pt}
\begin{center}
  {\small
    \href{https://github.com/fishaudio/fish-realtime}{\raisebox{-0.2ex}{\includegraphics[height=1.7ex]{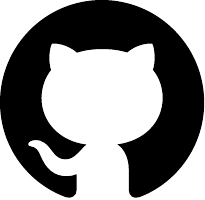}}}\quad\url{https://github.com/fishaudio/fish-realtime}\par
    \href{https://huggingface.co/fishaudio/realtime1-mini-atd}{\raisebox{-0.2ex}{\includegraphics[height=1.7ex]{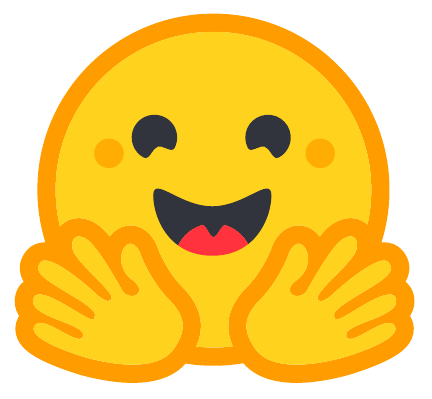}}}\quad\url{https://huggingface.co/fishaudio/realtime1-mini-atd}\par
    \href{https://fish.ai}{\raisebox{-0.2ex}{\includegraphics[height=1.7ex]{logos/logo.pdf}}}\quad\url{https://fish.ai}\par
  }
\end{center}

\let\oldabstract\abstract
\let\endoldabstract\endabstract
\renewenvironment{abstract}{
  \begin{center}
    \begin{minipage}{0.88\textwidth}
    \begin{oldabstract}}{
      \end{oldabstract}
    \end{minipage}
\end{center}}

\begin{abstract}
  \vspace{10pt}

  Natural spoken interaction with a voice agent requires knowing when to speak, wait, and yield the floor based on semantics, prosody, and conversational context.
  To enable this, we introduce Fish~Audio~Automatic~Turn~Detection (ATD), an open-weight multilingual streaming turn detector built to drop cleanly into modular voice-agent pipelines.
  Across multiple languages, ATD triggers revocable speculative reply drafting after semantically complete utterances and waits through brief mid-sentence pauses.
  During assistant playback, it separates backchannels such as ``mm-hmm'' from true barge-ins while filtering out third-party voices and background sounds.
  ATD combines a causal audio encoder with a 4B-parameter hybrid language-model backbone.
  It streams the user's audio in 320\,ms chunks alongside a binary assistant-state token, predicting a turn token per chunk in a single forward pass.
  On one NVIDIA H200, our internal multi-session serving engine reaches 7.5\,ms median per-chunk latency for a single session and 53.3\,ms 99th-percentile latency across 640 concurrent real-time sessions under sustained load.
  We release ATD's model weights on \textbf{\href{https://huggingface.co/fishaudio/realtime1-mini-atd}{Hugging Face}}.
  Readers can also explore and build voice agents at \textbf{\url{https://fish.ai}}.

\end{abstract}

\section{Introduction}\label{sec:intro}
\widowpenalty=10000 \clubpenalty=10000 \makeatletter\@clubpenalty=10000 \makeatother
\begin{figure}[!tb]
  \centering
  \includegraphics[width=\linewidth]{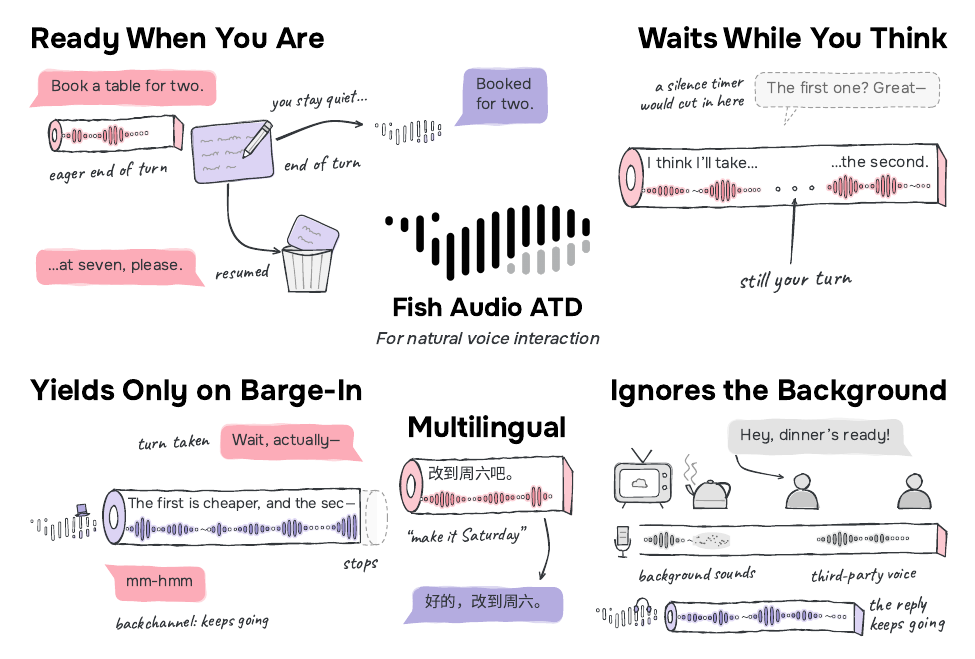}
  \caption{\textbf{Fish~Audio~ATD decides when a voice agent should listen, draft a reply, speak, and stop.}
    Pink marks user speech, violet marks assistant speech, and gray marks third-party and background sound.
    Clockwise from top left: speculative reply drafting (\emph{eager end of turn}, \emph{end of turn}, \emph{resumed}), waiting through mid-sentence pauses, ignoring third-party voices and background sounds, multilingual turn detection, and distinguishing backchannels from barge-ins.}
  \label{fig:teaser}
\end{figure}

Voice agents now hold spoken conversations with their users in real time~\citep{defossez2024moshi,wu2025mindpaced,roy2026personaplex}.
Such a conversation feels natural only when the agent replies as soon as the user has finished, yields when the user takes the floor, keeps speaking over a backchannel such as ``mm-hmm''~\citep{ward2000prosodic}, and waits through a brief pause.
Each of these behaviors depends on accurate turn detection~\citep{skantze2021turntaking}, which voice activity detection alone cannot provide.
Like a human listener, a turn detector must draw on what is said, how it is delivered prosodically, and the broader conversational context~\citep{sacks1974simplest,duncan1972some,levinson2015timing}.

Prior turn-taking systems navigate competing architectural tensions.
Classical voice activity detector (VAD) endpointers, such as Silero VAD and WebRTC VAD~\citep{silero2024vad,webrtc2026vad}, close a turn after a fixed stretch of silence~\citep{raux2008optimizing}, forcing a trade-off between interrupting thinking pauses and delaying responses after completed utterances.
Transcript-based classifiers~\citep{ekstedt2020turngpt,ten2025turndetection} leverage semantic content from automatic speech recognition (ASR) but discard prosodic cues, whereas joint-endpoint recognizers~\citep{chang2019joint} tie turn detection to a single ASR backbone.
Audio models such as Smart Turn and the LiveKit turn detector~\citep{pipecat2026smartturn,mou2026livekit,livekit2026turndetectordocs} recover prosody directly from speech, yet still wait for a VAD-detected pause.
Frame-synchronous models such as X2-Turn~\citep{fu2026x2turn} remove that VAD gate, but couple turn-state prediction to a joint speech recognizer.
Meanwhile, voice activity projection models~\citep{ekstedt2022voice,inoue2024realtime} take both speakers' audio streams and forecast who is likely to speak next rather than directly signaling turn transitions such as interruptions or backchannels.
End-to-end full-duplex speech models~\citep{nguyen2023generative,defossez2024moshi,veluri2024beyond,wang2024freezeomni} handle turn-taking and reply generation jointly, replacing the entire dialogue pipeline rather than serving as a modular component for existing cascades.

In this report, we present Fish~Audio~Automatic~Turn~Detection (ATD), a multilingual streaming turn detector designed to drop into modular voice-agent pipelines.
ATD leaves the agent's existing components in place and decides turns directly from streaming audio.
Its design rests on two technical choices:
\begin{itemize}[leftmargin=2em, itemsep=-0.2em, topsep=-0.1em, beginpenalty=10000]
  \item \textbf{Single-Pass Streaming Architecture.}
    ATD pairs a custom 0.6B-parameter causal audio encoder (Section~\ref{sec:architecture}) with a pre-trained Qwen3.5-4B backbone~\citep{qwen2026qwen35} whose eight blocks each stack three Gated DeltaNet layers~\citep{yang2025gated} and one gated full-attention layer~\citep{qiu2025gated}.
    The model reads only the user's audio channel in causal 320\,ms chunks, together with a per-chunk binary assistant-state token indicating whether the assistant is replying.
    Every chunk after the first fills its turn slot with a fixed placeholder instead of feeding back past turn tokens, allowing a single non-autoregressive forward pass per chunk (Section~\ref{sec:chunk-tokens}).
  \item \textbf{Explicit Turn-Token Formulation.}
    Rather than predicting a single end-of-turn score or binary speech activity, ATD classifies each chunk into one of eight turn tokens: five event tokens (\emph{turn taken}, \emph{backchannel}, \emph{eager end of turn}, \emph{resumed}, \emph{end of turn}) and three background tokens (\emph{user silent}, \emph{user speaking}, \emph{third party}) that leave the turn unchanged.
    ATD supervises \emph{eager end of turn}, \emph{resumed}, and \emph{end of turn} as separate event tokens that split tentative turn completion from final commit (Section~\ref{sec:eager}).
    Conditioned on the assistant-state token, \emph{turn taken} marks a user turn start or barge-in, whereas \emph{backchannel} marks brief contentless utterances while the assistant is replying (Section~\ref{sec:chunk-tokens}).
\end{itemize}

These choices enable five capabilities, each illustrated by one panel of Figure~\ref{fig:teaser}:
\begin{itemize}[leftmargin=2em, itemsep=-0.2em, topsep=-0.1em, beginpenalty=10000]
  \item \textbf{Speculative Reply Drafting.}
    When the user pauses after a semantically complete utterance, ATD emits \emph{eager end of turn} so the agent can start drafting a reply.
    The agent commits playback on \emph{end of turn} once a short confirmation window closes, or discards the draft on \emph{resumed} if the user keeps speaking.
  \item \textbf{Waiting Through Mid-Turn Pauses.}
    When the user pauses mid-utterance before the thought is complete, ATD withholds \emph{eager end of turn} and emits \emph{end of turn} only after a longer silence timeout, so the agent keeps listening through brief pauses rather than cutting in (Section~\ref{sec:eager}).
  \item \textbf{Background and Third-Party Filtering.}
    Competing voices, television audio, and isolated non-user sounds map to the dedicated \emph{third party} background token, so the active turn and assistant playback continue (Section~\ref{sec:chunk-tokens}).
  \item \textbf{Multilingual Turn Detection.}
    ATD detects turn ends, mid-turn pauses, backchannels, and barge-ins across diverse languages, capturing language-specific semantics and prosody directly from audio (Section~\ref{sec:evaluation}).
  \item \textbf{Backchannels and Barge-In.}
    While the assistant speaks, contentless utterances such as acknowledgments, fillers, or laughter map to \emph{backchannel} so playback continues, whereas user speech carrying semantic content maps to \emph{turn taken} and stops the assistant's reply.
\end{itemize}

ATD runs on a multi-session serving engine that keeps every session resident on the GPU, paired with a lightweight client decode chain and bridge that convert per-chunk turn logits into valid event tokens and agent actions (Section~\ref{sec:inference}).
On one NVIDIA H200~\citep{nvidia2026h200}, it serves a single session at 7.5\,ms median per-chunk latency and scales to 640 concurrent real-time sessions at 53.3\,ms 99th-percentile (p99) latency under sustained load, with no chunk exceeding the 320\,ms period.

On an internal English real-conversation test set, the deployed decode chain reaches 92.5\% \emph{end of turn}, 90.7\% \emph{eager end of turn}, and 92.3\% \emph{backchannel} F1 (Section~\ref{sec:evaluation}).
Across ten evaluated languages, it achieves 85.3\% to 92.8\% \emph{end of turn} F1.
Across Full-Duplex-Bench v1.5~\citep{lin2025fullduplexbench15}, a cascaded voice agent built on ATD with confirmation-window semantic pause verification reaches 0.81 interruption Respond while sustaining 0.86 to 0.95 Resume across backchannels, third-person remarks, and background speech.
On Cekura turn-bench~\citep{cekura2026turnbench}, the same ATD cascade reaches 89.3\% overall at 1,068\,ms median reply onset in the quiet condition and 86.3\% to 91.7\% overall, with an 88.5\% mean, across all six channel and noise conditions.
In closed-loop robustness tests, ATD remains resilient across competing speech, music, and ambient noise down to $-10$\,dB signal-to-noise ratio (SNR).

To support research and development on voice agents, ATD's model weights are publicly available on \textbf{\href{https://huggingface.co/fishaudio/realtime1-mini-atd}{Hugging Face}}.
For hands-on use, readers can try and build voice agents at \textbf{\url{https://fish.ai}}.

\section{Architecture}\label{sec:architecture}

\begin{figure}[t]
  \centering
    \includegraphics[width=0.759\linewidth]{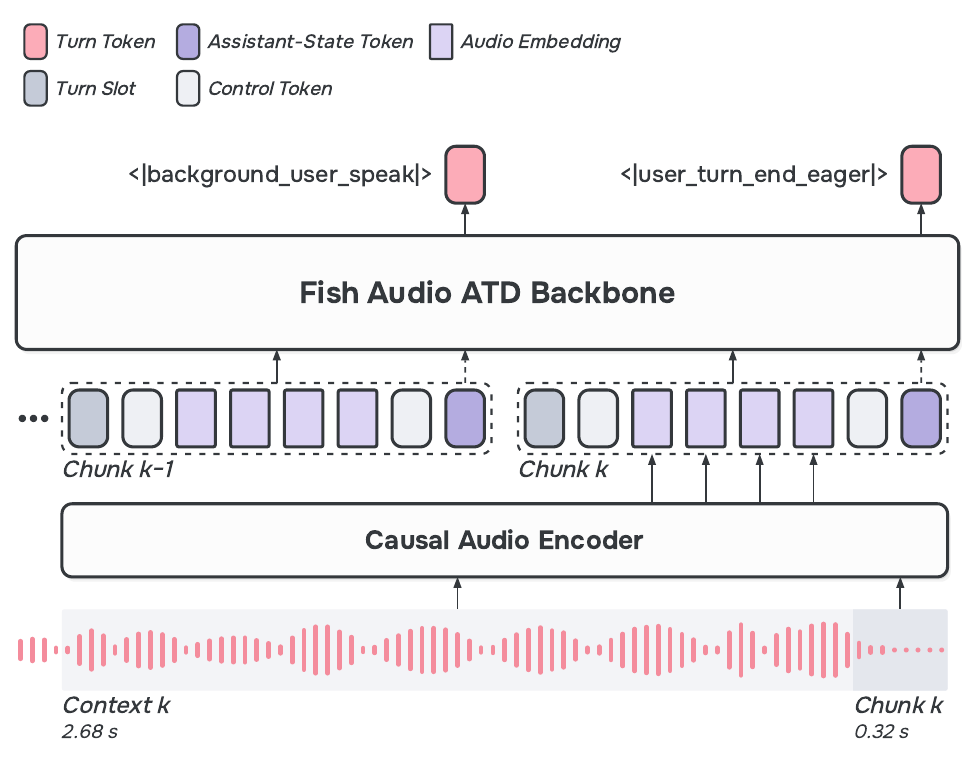}
    \caption{\textbf{Fish~Audio~ATD architecture.}
    Each 320\,ms chunk appends an eight-token chunk row to the backbone: a fixed turn-slot placeholder (no output feedback), four causal audio-encoder embeddings from the 3.0\,s window (Context~$k$ and Chunk~$k$) between audio control tokens, and the agent-written assistant-state token.
    Turn-token logits are read out at the assistant-state token position, here emitting \dtok{<|background_user_speak|>} at Chunk~$k-1$ and \dtok{<|user_turn_end_eager|>} at Chunk~$k$.}
  \label{fig:arch}
\end{figure}

ATD consists of a 0.6B-parameter causal streaming audio encoder and a 4B-parameter language-model backbone (Figure~\ref{fig:arch}).
At every 320\,ms chunk, it encodes the user-channel audio alongside the assistant-state token and outputs logits over the eight turn tokens in a single forward pass without autoregressive sampling.

\subsection{Audio Input}\label{sec:audio-input}

The audio frontend takes 16\,kHz audio from the user channel and extracts a 128-band log-mel spectrogram using 25\,ms analysis windows with a 10\,ms hop.
It operates causally across each session under fixed scaling without per-utterance statistics or gain normalization, preserving absolute loudness cues that distinguish user speech from silence and distant background sound.

At each 320\,ms chunk~$k$, a custom causal audio encoder processes a 3.0\,s log-mel window consisting of 2.68\,s of preceding audio context, labeled Context~$k$ in Figure~\ref{fig:arch}, followed by the new 0.32\,s Chunk~$k$.
A convolutional stack downsamples the frame rate by a factor of 8, to one frame every 80\,ms, followed by 32 causal Transformer layers~\citep{vaswani2017attention} of width 1,280 and a two-layer projection into the backbone's hidden dimension.
Context~$k$ provides local acoustic context inside the encoder, while only the final four output frames covering the 320\,ms Chunk~$k$ are passed to the backbone as its audio embeddings.
Once appended, these embeddings are fixed in the backbone's history, enabling strictly incremental per-chunk inference without re-encoding past chunks.

\subsection{Backbone}\label{sec:backbone}

The backbone is initialized from Qwen3.5-4B~\citep{qwen2026qwen35}, a 32-layer dense language model with a hidden size of 2,560. It stacks eight blocks, each combining three Gated DeltaNet layers~\citep{yang2025gated} with one gated full-attention layer~\citep{qiu2025gated}.
The Gated DeltaNet layers carry the history in a constant-size recurrent state, so session memory grows with context length only through the eight full-attention layers, which retain exact access to the entire context.
The backbone keeps the language model's tied input and output embeddings and extends the vocabulary with the audio-start and audio-end control tokens alongside the eleven turn and state tokens in Table~\ref{table:tokens} (Appendix~\ref{app:tokens}).

\subsection{Chunk Format and Turn Tokens}\label{sec:chunk-tokens}

Every chunk~$k$ appends an eight-token chunk row to the backbone (the dashed Chunk~$k-1$ and Chunk~$k$ rows in Figure~\ref{fig:arch}):
\begin{equation}
  \bigl[\, t_k,\; \text{\dtok{<|audio_start|>}},\; \mathbf{a}_{k,0},\; \mathbf{a}_{k,1},\; \mathbf{a}_{k,2},\; \mathbf{a}_{k,3},\; \text{\dtok{<|audio_end|>}},\; s_k \,\bigr],
  \label{eq:chunk-row}
\end{equation}
where $t_k$ is the turn slot, \dtok{<|audio_start|>} and \dtok{<|audio_end|>} are the audio control tokens, $\mathbf{a}_{k,0}, \dots, \mathbf{a}_{k,3}$ are the four embeddings from the causal audio encoder, and $s_k \in \{\text{\dtok{<|asst_playing|>}}, \text{\dtok{<|asst_idle|>}}\}$ is the input-only assistant-state token indicating whether an assistant reply is in progress.
On the first chunk ($k = 0$), $t_0$ holds the initial background token, typically \emph{user silent}. On every subsequent chunk ($k \ge 1$), $t_k$ is the fixed placeholder \dtok{<|turn_slot|>} so the model never reads back its own previous predictions and runs a single non-autoregressive forward pass per chunk.

At each chunk~$k$, the model predicts a turn token from the backbone hidden state $\mathbf{h}_k$ at the assistant-state token position $s_k$ (shown above the backbone for Chunk~$k-1$ and Chunk~$k$ in Figure~\ref{fig:arch}). Output scoring is restricted to the set $\mathcal{T}$ of eight turn tokens:
\begin{equation}
  \hat{y}_k = \operatorname*{arg\,max}_{v \in \mathcal{T}} \; \mathbf{E}_v^{\top}\mathbf{h}_k,
  \qquad
  p_k(v) = \frac{\exp\bigl(\mathbf{E}_v^{\top}\mathbf{h}_k\bigr)}{\sum_{u \in \mathcal{T}} \exp\bigl(\mathbf{E}_u^{\top}\mathbf{h}_k\bigr)},
  \label{eq:readout}
\end{equation}
where $\mathbf{E}_v$ is row~$v$ of the output embedding matrix $\mathbf{E}$, $\hat{y}_k$ is the per-chunk argmax prediction, and $p_k(v)$ is the per-chunk turn-token probability distribution.

\begin{figure}[t]
  \centering
    \includegraphics[width=\linewidth]{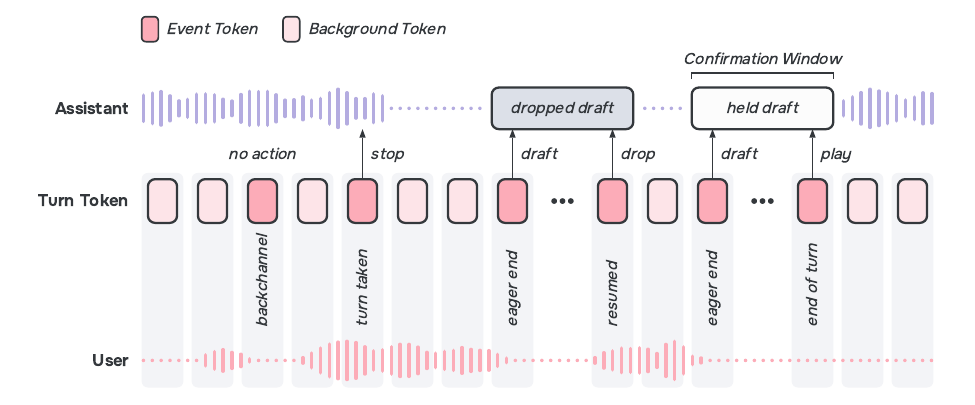}
    \caption{\textbf{Turn tokens and agent actions over one exchange.}
    A \emph{backchannel} leaves playback uninterrupted (no action), whereas a barge-in with semantic content emits \emph{turn taken} and stops the reply.
    Each \emph{eager end of turn}, labeled \emph{eager end}, starts a draft that is either discarded upon \emph{resumed} (gray dropped draft) or kept as a held draft across the bracketed confirmation window and played upon \emph{end of turn}. Chunk positions are schematic.}
  \label{fig:timeline}
\end{figure}

The eight turn tokens comprise five event tokens and three background tokens (Table~\ref{table:tokens}, Appendix~\ref{app:tokens}).
The three background tokens, \emph{user silent}, \emph{user speaking}, and \emph{third party}, are emitted on chunks without a turn transition. The \emph{third party} background token marks non-user sound such as interfering voices or isolated background sounds while the user is silent, and never changes the turn.
Among the five event tokens, \emph{turn taken} opens a user turn when the user speaks with semantic content under any assistant state, or gives a contentless utterance such as an acknowledgment or filler while the assistant is \emph{idle}, signaling the agent to stop playback and listen (the \emph{stop} arrow in Figure~\ref{fig:timeline}).
Conversely, \emph{backchannel} marks a contentless utterance while the assistant is \emph{playing}, leaving playback uninterrupted (\emph{no action} on the left of Figure~\ref{fig:timeline}).
The remaining three event tokens, \emph{eager end of turn}, \emph{resumed}, and \emph{end of turn}, separate tentative turn completion from final commit (Section~\ref{sec:eager}).

\subsection{Eager End of Turn and Speculative Reply}\label{sec:eager}

At the first silent chunk after speech, words and prosody already indicate whether the utterance is semantically complete, but only subsequent chunks reveal whether the user has truly finished speaking or is about to continue.
ATD emits a dedicated token for each decision on the right of Figure~\ref{fig:timeline}: \emph{eager end of turn} (labeled \emph{eager end}) at the first silent chunk after a semantically complete utterance, \emph{end of turn} at the close of a short confirmation window of silence, and \emph{resumed} whenever the user speaks again before that window closes.
Upon \emph{eager end of turn}, the agent closes the user's segment, starts a speculative \emph{draft} through the downstream reply model and text-to-speech (TTS) service, and holds the audio without playing it as a \emph{held draft} (the white box in the Assistant channel, Figure~\ref{fig:timeline}).
Upon \emph{resumed}, it discards the draft (\emph{drop} on the gray \emph{dropped draft}, Figure~\ref{fig:timeline}), reopens the user's segment, and rolls back the reply model's state.
Upon \emph{end of turn}, it begins playback (\emph{play} on the \emph{held draft}, Figure~\ref{fig:timeline}) as soon as the draft's first audio is ready, overlapping reply generation with the confirmation window.

The \emph{eager end of turn} decision reflects semantic completeness alone and leaves to the downstream reply model whether the utterance warrants a reply.
A pause after a complete utterance therefore triggers \emph{eager end of turn} even when the user later continues.
By contrast, a pause after an incomplete utterance yields no \emph{eager end of turn}, and \emph{end of turn} follows only after a longer silence timeout.

\section{Training}\label{sec:training}

ATD combines the pre-trained Qwen3.5-4B language model~\citep{qwen2026qwen35} with our pre-trained causal audio encoder (Section~\ref{sec:architecture}) and is trained in three stages.
Stage~1 trains only the encoder's two-layer output projection for audio-text alignment, keeping the causal audio encoder and the backbone frozen.
Stage~2 unfreezes the causal audio encoder alongside the output projection for speech understanding while keeping the backbone frozen.
Stage~3 starts from the Stage~2 weights and jointly trains the causal audio encoder, the output projection, and the backbone for turn detection (Section~\ref{sec:chunk-tokens}) on dual-channel conversational data.

\subsection{Objective}\label{sec:objective}

Stage~3 applies the standard cross-entropy loss over the extended vocabulary~$\mathcal{V}$ to the turn token predicted at the assistant-state token position $s_k$ of each supervised chunk~$k$, while the audio embeddings, the two audio control tokens, the turn slot, and the assistant-state token serve as context.
Let $\mathcal{S}$ denote the set of supervised chunks in a training batch, and for each chunk $k \in \mathcal{S}$, let $\mathbf{h}_k$ be the backbone hidden state at position~$s_k$ and $y_k \in \mathcal{T}$ be the target turn token (Section~\ref{sec:chunk-tokens}).
The turn-detection loss is
\begin{equation}
  \mathcal{L} = -\frac{1}{|\mathcal{S}|} \sum_{k \in \mathcal{S}} \log \frac{\exp\bigl(\mathbf{E}_{y_k}^{\top}\mathbf{h}_k\bigr)}{\sum_{u \in \mathcal{V}} \exp\bigl(\mathbf{E}_u^{\top}\mathbf{h}_k\bigr)},
  \label{eq:loss}
\end{equation}
where $\mathbf{E}_u$ is row~$u$ of the output embedding matrix~$\mathbf{E}$ as in Equation~\ref{eq:readout}.

\section{Serving Engine}\label{sec:inference}

A session is one conversation served by ATD, where each 320\,ms chunk extends the context without feeding past predicted turn tokens back (Section~\ref{sec:chunk-tokens}) and must complete well before the next chunk arrives.
In this section, we describe our multi-session production serving engine, the client decode chain and bridge, and single-GPU concurrency, latency, and numerical fidelity against a single-session BF16 reference implementation.

\subsection{Resident Sessions}\label{sec:inference-sessions}

\begin{figure}[t]
  \centering
  \includegraphics[width=\linewidth]{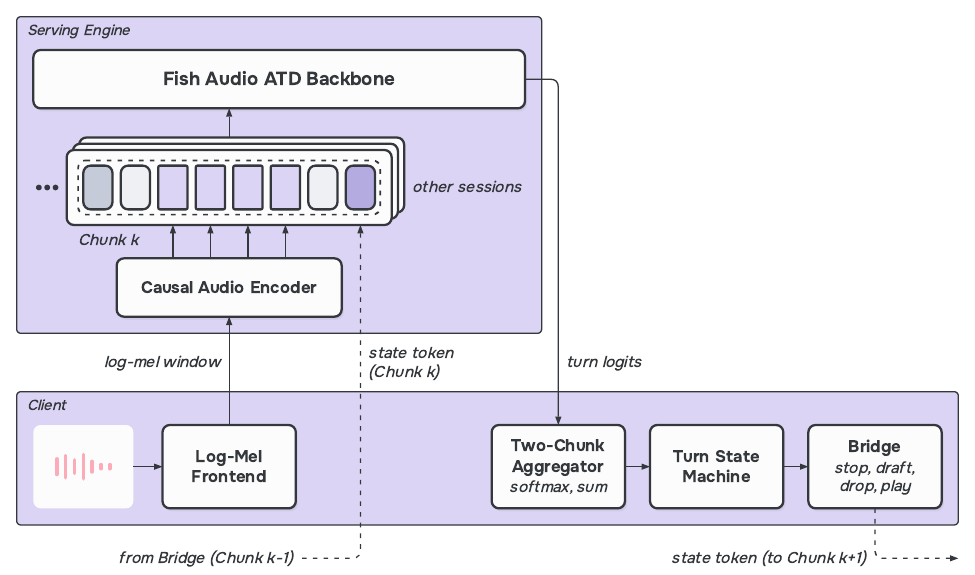}
  \caption{\textbf{One chunk of a resident session.}
    The client (bottom) streams each chunk's log-mel window and assistant-state token to the serving engine (top), which encodes the audio, appends Chunk~$k$'s row to the session's persistent KV cache and recurrent state alongside other batched sessions, and returns turn logits.
    The decode chain (two-chunk aggregator and turn state machine) and bridge run on the client without feeding turn tokens back, returning only the updated \emph{playing} or \emph{idle} assistant-state token for Chunk~$k+1$ along the dashed path. Token colors follow Figure~\ref{fig:arch}.}
  \label{fig:engine}
\end{figure}

Because ATD never reads back its own predictions after the first chunk, our serving engine holds each active conversation as a resident GPU request that opens once, grows by one eight-token row per chunk, and closes when the call ends (Figure~\ref{fig:engine}).
For each chunk, the client (bottom of Figure~\ref{fig:engine}) sends the log-mel window and the binary assistant-state token from the bridge (Section~\ref{sec:inference-client}) to the serving engine (top of Figure~\ref{fig:engine}).
In each serving round, the engine batches the newly arrived chunks across all waiting sessions (shown as the stacked cards labeled \emph{other sessions} behind Chunk~$k$ in Figure~\ref{fig:engine}), places each session's assistant-state token into its chunk row, encodes the audio windows, and runs one batched incremental forward pass over the eight new tokens per session.
It then returns each session's eight turn logits while retaining the key--value (KV) cache~\citep{pope2022efficiently} of the eight full-attention layers alongside the recurrent state of the 24 Gated DeltaNet layers.

With only eight new tokens per chunk, unoptimized serving is bounded by KV-cache capacity and per-step launch overhead rather than GPU compute.
Our serving engine addresses both limits through two choices:
\begin{itemize}[leftmargin=2em, itemsep=-0.2em, topsep=0.15em]
  \item \textbf{Resident hybrid state with dynamic FP8 KV caching.}
    Model weights stay in BF16 and the persistent recurrent state of the 24 Gated DeltaNet layers stays in FP32, while the persistent KV cache of the eight full-attention layers is stored in FP8, halving per-session KV memory.
    Each session supports up to 2,000 chunks (about 10.7 minutes) of context, with FP8 KV memory allocated on demand in 64-chunk blocks, freeing blocks beyond the initial block on context reset and all blocks on session close.
    New sessions are rejected once capacity is reached, and if a growing session ever exhausts the pool, that session is closed rather than stalling the server.
  \item \textbf{Whole-round CUDA graph capture and fused kernels.}
    Because each chunk follows a fixed-shape non-autoregressive step, the engine captures the full per-round GPU path into CUDA graphs for batch sizes up to 64, sub-batching larger rounds across captured graphs and covering audio encoding, the eight-token backbone step, and the constrained eight-token turn read-out.
    Custom fused kernels for the audio encoder and Gated DeltaNet updates, paired with split-KV full attention over FP8 queries and KV cache, further reduce per-step launch and memory overhead.
\end{itemize}

On the client, streaming log-mel features (Section~\ref{sec:audio-input}) are ready 15\,ms after each chunk ends because each 25\,ms analysis window extends 15\,ms past its 10\,ms hop.
New sessions open with a brief silent user-audio preroll under the \emph{idle} assistant-state token to populate the initial context and avoid cold-start artifacts when a caller speaks immediately.
Its turn logits are ignored by the client decode chain until live user audio begins.
Once a session context passes 906 chunks (about 290\,s), the client resets it at the next quiet pause when no user turn or speculative draft is active, clearing its KV cache and recurrent state without closing the session and carrying forward the latest background token into the first chunk of the new context.
If no quiet pause occurs before the 2,000-chunk context cap, the client triggers a hard reset of the session context at the cap.

\subsection{Client Decode Chain and Bridge}\label{sec:inference-client}

The client decode chain converts the model's per-chunk turn logits into a valid sequence of event tokens using a \emph{two-chunk aggregator} followed by a \emph{turn state machine} (Figure~\ref{fig:engine}).
For each event token $e \in \mathcal{E} \subset \mathcal{T}$ (the five event tokens in Table~\ref{table:tokens}, Appendix~\ref{app:tokens}), the two-chunk aggregator takes the eight-token softmax probabilities $p_k(v)$ from Equation~\ref{eq:readout} and sums each event's probability over the previous and current chunks:
\begin{equation}
  S_k(e) = p_{k-1}(e) + p_k(e), \qquad e \in \mathcal{E},
  \label{eq:agg}
\end{equation}
with $p_{k-1}(e) = 0$ on the first chunk of a session context.
At each chunk, the aggregator emits the highest-scoring eligible event with $S_k(e) \ge \theta$, opening a short cooldown window for that event so a single boundary does not fire repeatedly across adjacent chunks.
If no event is emitted, the per-chunk argmax~$\hat{y}_k$ from Equation~\ref{eq:readout} passes through when it is a background token and otherwise maps to its corresponding background token (\emph{user silent} for \emph{eager end of turn} and \emph{end of turn}, and \emph{user speaking} for \emph{turn taken}, \emph{backchannel}, and \emph{resumed}).
The turn state machine then tracks three turn states, \emph{no turn}, \emph{in turn}, and \emph{eager pending}, to enforce valid event sequences across chunks.
From \emph{no turn}, \emph{turn taken} opens a user turn and moves to \emph{in turn}, \emph{resumed} maps to \emph{user speaking} while opening \emph{in turn}, and \emph{backchannel} and \emph{user speaking} pass through while recording user speech since the last turn.
An \emph{eager end of turn} or \emph{end of turn} in \emph{no turn} is suppressed to \emph{user silent} if no user speech was recorded, and otherwise enters \emph{eager pending} or emits \emph{end of turn}, respectively.
From \emph{in turn}, \emph{eager end of turn} enters \emph{eager pending}, \emph{end of turn} or a sustained silence timeout emits \emph{end of turn} and returns to \emph{no turn}, and redundant \emph{turn taken}, \emph{backchannel}, or \emph{resumed} events map to \emph{user speaking}.
From \emph{eager pending}, any user speech emits \emph{resumed} and returns to \emph{in turn}, repeated \emph{eager end of turn} maps to \emph{user silent}, and \emph{end of turn} or elapsed silence across the confirmation window emits \emph{end of turn} and returns to \emph{no turn}.

The \emph{bridge} executes the agent actions of Table~\ref{table:tokens} (Appendix~\ref{app:tokens}): it stops playback on \emph{turn taken}, starts a speculative draft on \emph{eager end of turn}, discards the draft on \emph{resumed}, plays the draft on \emph{end of turn}, and ignores \emph{backchannel} tokens while the assistant is \emph{playing} and handles them as \emph{turn taken} while \emph{idle}.
After executing each chunk's action, the bridge sends the updated \emph{playing} or \emph{idle} assistant-state token for Chunk~$k+1$ back to the serving engine along the dashed path in Figure~\ref{fig:engine}.

\subsection{Latency, Concurrency, and Numerical Fidelity}\label{sec:inference-latency}

We benchmark our serving engine on one NVIDIA H200 by streaming precomputed log-mel features and assistant-state tokens over loopback at the real-time 320\,ms rate, with session arrival times drawn uniformly at random across the 320\,ms interval (Table~\ref{table:latency}).
For a single session, our engine reaches 7.5\,ms median latency versus 55.3\,ms for an unoptimized BF16 reference on the same GPU (a 7.4$\times$ speedup).
To test steady-state load, we run a 10-minute soak at 640 concurrent sessions whose context lengths span uniformly up to the 2,000-chunk cap while sessions continuously close and reopen.
Latency stays at 53.3\,ms p99 with zero errors and a worst-case chunk latency of 138.3\,ms, well under the 320\,ms real-time budget, while maintaining 100\% CUDA graph replay at 87\% median GPU utilization and 677\,W mean power out of the 700\,W thermal design power.

Because the dynamic KV pool allocates memory on demand, it holds up to 383 sessions if all grow to the full 2,000-chunk cap at once, but serves 640 concurrent sessions when session start ages are staggered across the 2,000-chunk lifecycle, averaging 1,000 chunks in the soak.
Since production clients soft-reset context at quiet pauses past 906 chunks (Section~\ref{sec:inference-sessions}), typical context length stays below the soak average.

\begin{table}[t]
  \centering
  \caption{\textbf{Per-chunk serving latency on one NVIDIA H200} (all in ms). Median (p50), 95th-percentile (p95), and 99th-percentile (p99) loopback latency from log-mel send to result receipt, including queuing, across fresh sessions and a 10-minute aged-KV churn soak with context depths up to 2,000 chunks.}
  \label{table:latency}
  \small
  \setlength{\tabcolsep}{10pt}
  \renewcommand{\arraystretch}{1.18}
  \begin{tabular}{@{}lccc@{}}
    \toprule
    \textbf{Sessions} & \textbf{p50} $\downarrow$ & \textbf{p95} $\downarrow$ & \textbf{p99} $\downarrow$ \\
    \midrule
    1   & 7.5  & 8.0  & 8.2  \\
    64  & 8.9  & 12.2 & 13.0 \\
    128 & 10.1 & 13.7 & 14.6 \\
    256 & 11.7 & 15.2 & 16.3 \\
    400 & 13.7 & 18.6 & 20.7 \\
    640 & 20.7 & 27.7 & 31.8 \\
    \midrule
    640 (10-min aged-KV churn) & 31.7 & 46.9 & 53.3 \\
    \bottomrule
  \end{tabular}
\end{table}

Across concurrent conversational evaluation runs on our engine, event-level precision and recall stay within 0.15 percentage points of the single-session BF16 reference for both raw argmax and the deployed decode chain, with at most 0.15\% chunk-level top-token disagreement.
Pairwise chunk-level disagreement across 1-session, 64-session, and full-set concurrent runs stays at most 0.16\%, and disagreement against BF16 KV remains low even at the full 2,000-chunk cap, rising from at most 0.10\% in the first 500 chunks to at most 0.27\% in the final 500 chunks.

\section{Evaluation}\label{sec:evaluation}

\renewcommand{\topfraction}{0.95}\renewcommand{\bottomfraction}{0.9}\renewcommand{\textfraction}{0.04}\renewcommand{\floatpagefraction}{0.85}
\setcounter{topnumber}{3}\setcounter{bottomnumber}{2}\setcounter{totalnumber}{4}
\setlength{\textfloatsep}{9.5pt plus 2pt minus 2pt}
\setlength{\intextsep}{6.5pt plus 2pt minus 2pt}
\setlength{\abovecaptionskip}{4.5pt}
\setlength{\belowcaptionskip}{0pt}

We evaluate ATD across four complementary suites covering both standalone turn detection and cascaded voice-agent deployment.
Section~\ref{sec:eval-events} measures standalone turn-event detection and ten-language generalization on internal conversational test sets.
Sections~\ref{sec:eval-fdb} and~\ref{sec:eval-turnbench} run ATD inside a cascaded voice agent, testing overlapping speech and full-duplex timing on Full-Duplex-Bench~\citep{lin2025fullduplexbench,lin2025fullduplexbench15} and mid-turn pauses and degraded line conditions on Cekura turn-bench~\citep{cekura2026turnbench}.
Finally, Section~\ref{sec:eval-robustness} stress-tests standalone turn-end robustness under continuous background sound.

\subsection{Evaluation Setup}\label{sec:eval-setup}

\textbf{Open-loop and closed-loop protocols.}
We evaluate ATD under both open-loop and closed-loop protocols to separate standalone detection accuracy from live state feedback.
In open-loop replay, the per-chunk assistant-state token (\emph{idle} or \emph{playing}) comes from the recorded assistant channel rather than from ATD's own predictions.
We use this mode on our internal conversational test sets (Section~\ref{sec:eval-events}) to compare raw per-chunk argmax against the deployed decode chain of Section~\ref{sec:inference-client}.
In closed-loop evaluation, the assistant state is instead driven by the system's own turn decisions.
We use closed-loop evaluation in two settings: live cascaded voice-agent runs on public benchmarks (Sections~\ref{sec:eval-fdb} and~\ref{sec:eval-turnbench}), and detector-only noise sweeps where a deterministic playback-state simulator replaces the live cascade so that reply timing stays identical across all background conditions (Section~\ref{sec:eval-robustness}).

\textbf{Event-level scoring.}
For open-loop evaluation in Section~\ref{sec:eval-events}, we score each of the five turn-event tokens of Section~\ref{sec:chunk-tokens} by event-level precision, recall, and F1.
We avoid per-chunk accuracy because turn transitions are sparse and most 320\,ms chunks carry background tokens, making raw chunk accuracy uninformative.
Reference events are annotated under the same criteria used for training.
Each reference event matches the earliest unmatched same-type prediction within a discrete tolerance window around its chunk index: $[-1, +6]$ chunks, spanning $[-0.32, +1.92]$\,s, for \emph{turn taken}, \emph{backchannel}, and \emph{end of turn}, and $[-1, +2]$ chunks, spanning $[-0.32, +0.64]$\,s, for \emph{eager end of turn} and \emph{resumed}.
Any unmatched prediction outside unannotated ambiguous speech spans, including duplicate emissions inside an already matched window, counts as a false positive.

\textbf{Cascaded voice agent.}
On Full-Duplex-Bench and Cekura turn-bench (Sections~\ref{sec:eval-fdb} and~\ref{sec:eval-turnbench}), ATD runs with the deployed decode chain and the bridge of Section~\ref{sec:inference-client} inside a cascaded voice agent served locally on NVIDIA H200 GPUs.
The cascade pairs ATD with our audio language model, Realtime1-Mini-Thinker~\citep{fishaudio2026realtime1mini}, and our production streaming TTS model, Fish Audio Drama 3~\citep{fishaudio2026drama3}, without separate ASR in the reply path.
To handle long mid-turn pauses, Realtime1-Mini-Thinker also runs single-pass semantic pause verification alongside speculative drafting on \emph{eager end of turn}, holding first reply playback past commit under the \emph{idle} assistant state when the caller's utterance appears incomplete (Appendix~\ref{app:protocol}).

\vspace{-2.5pt}
\subsection{Conversational Event Detection}\label{sec:eval-events}

Table~\ref{table:events} reports event detection on our 13.7-hour internal English real-conversation test set.
Relative to raw per-chunk argmax, the deployed decode chain suppresses duplicate emissions across adjacent chunks, lifting \emph{end of turn} precision by 9.3 percentage points to 91.3\% and improving F1 across four of the five event types, reaching 92.5\% on \emph{end of turn} and 92.3\% on \emph{backchannel}.
Only \emph{resumed} F1 drops, from 85.9\% to 80.3\%, because the turn state machine restricts \emph{resumed} to an active \emph{eager end of turn} confirmation window, while raw argmax emits it independently.
As a result, any missed or false \emph{eager end of turn} also penalizes \emph{resumed}.

\begin{table}[!ht]
  \vspace{2.5pt}
  \centering
  \caption{\textbf{Event detection on the internal English real-conversation test set.} Precision (P), recall (R), and F1 (all in \%) for raw argmax and the deployed decode chain. \textbf{Bold}: best per column.}
  \label{table:events}
  \footnotesize
  \setlength{\tabcolsep}{4.4pt}
  \renewcommand{\arraystretch}{1.06}
  \begin{tabular}{@{}lccccccccccccccc@{}}
    \toprule
    \multirow{2}{*}{\textbf{Decoding}} & \multicolumn{3}{c}{\textbf{End of turn} $\uparrow$} & \multicolumn{3}{c}{\textbf{Eager end of turn} $\uparrow$} & \multicolumn{3}{c}{\textbf{Resumed} $\uparrow$} & \multicolumn{3}{c}{\textbf{Turn taken} $\uparrow$} & \multicolumn{3}{c}{\textbf{Backchannel} $\uparrow$} \\
    \cmidrule(lr){2-4}\cmidrule(lr){5-7}\cmidrule(lr){8-10}\cmidrule(lr){11-13}\cmidrule(lr){14-16}
    & P & R & F1 & \makebox[2.2em][c]{P} & \makebox[2.2em][c]{R} & \makebox[2.2em][c]{F1} & P & R & F1 & P & R & F1 & P & R & F1 \\
    \midrule
    Raw argmax & 82.0 & 92.1 & 86.8 & 84.2 & 89.7 & 86.9 & \textbf{87.5} & \textbf{84.4} & \textbf{85.9} & 88.0 & \textbf{83.4} & 85.6 & 92.5 & \textbf{90.4} & 91.5 \\
    Deployed chain & \textbf{91.3} & \textbf{93.8} & \textbf{92.5} & \textbf{91.1} & \textbf{90.3} & \textbf{90.7} & 80.3 & 80.3 & 80.3 & \textbf{90.6} & 82.5 & \textbf{86.4} & \textbf{96.2} & 88.6 & \textbf{92.3} \\
    \bottomrule
  \end{tabular}\par\vspace{3.5pt}
\end{table}

Table~\ref{table:multilingual} reports deployed-chain event F1 across ten languages on an 85.8-hour internal multilingual conversational test set.
Core turn-boundary detection generalizes across diverse language families, with \emph{end of turn} and \emph{eager end of turn} above 85\% in every language and \emph{turn taken} above 82\%.
By contrast, \emph{backchannel} varies most across languages, ranging from 67.2\% in Portuguese and 71.3\% in Italian up to 82.8\% to 85.8\% in Russian, Japanese, Korean, and English.
Across all ten languages, \emph{resumed} F1 spans 72.9\% to 79.8\%, remaining lower than \emph{end of turn} and \emph{eager end of turn} due to the state-machine coupling observed in Table~\ref{table:events}.

\begin{table}[!t]
  \centering
  \caption{\textbf{Multilingual conversational evaluation.} Deployed-chain event F1 (\%) across ten languages on an internal multilingual conversational test set.}
  \label{table:multilingual}
  \small
  \setlength{\tabcolsep}{7pt}
  \renewcommand{\arraystretch}{1.11}
  \begin{tabular}{@{}lccccc@{}}
    \toprule
    \multirow{2}{*}{\textbf{Language}} & \multicolumn{5}{c}{\textbf{Event F1} $\uparrow$} \\
    \cmidrule(lr){2-6}
    & End of turn & Eager end of turn & Resumed & Turn taken & Backchannel \\
    \midrule
    Chinese & 90.6 & 90.6 & 75.0 & 86.7 & 79.5 \\
    English & 92.8 & 92.2 & 79.8 & 89.1 & 85.8 \\
    French & 87.9 & 89.0 & 75.3 & 85.5 & 75.0 \\
    German & 91.3 & 90.1 & 77.4 & 87.5 & 75.1 \\
    Italian & 85.3 & 86.4 & 72.9 & 83.1 & 71.3 \\
    Japanese & 90.8 & 89.1 & 74.4 & 82.2 & 84.4 \\
    Korean & 90.7 & 89.2 & 73.8 & 86.9 & 84.8 \\
    Portuguese & 88.6 & 88.8 & 75.7 & 86.6 & 67.2 \\
    Russian & 89.4 & 88.7 & 74.1 & 86.9 & 82.8 \\
    Spanish & 88.7 & 88.7 & 75.2 & 85.2 & 79.2 \\
    \bottomrule
  \end{tabular}
\end{table}

\vspace{-2.5pt}
\subsection{Full-Duplex-Bench}\label{sec:eval-fdb}

We evaluate our cascaded voice agent across all subsets of Full-Duplex-Bench v1.5~\citep{lin2025fullduplexbench15} and v1.0~\citep{lin2025fullduplexbench} through each benchmark's official evaluation pipeline (Appendix~\ref{app:protocol}).

Full-Duplex-Bench v1.5 injects four types of overlapping speech during assistant playback: interruptions, backchannels, third-person remarks, and background speech.
Table~\ref{table:fdb15} reports the benchmark judge's Respond and Resume rates, measuring how often the agent yields to address overlapping speech versus continuing its active reply (distinct from ATD's \emph{resumed} event).
Commercial real-time APIs such as GPT-Realtime 2.1~\citep{openai2026gptrealtime21}, Higgs Realtime 1.5~\citep{boson2026higgsrealtime15}, and Gemini 4 Live~\citep{li2026gemini4live} respond readily to interruptions at 0.83 to 0.90, yet break down on third-person and background speech at only 0.05 to 0.47 Resume.
By separating \emph{turn taken} from \emph{backchannel} and \emph{third party}, ATD sustains 0.86 to 0.95 Resume across all three non-interruption subsets and ties for the lowest third-person Respond in Table~\ref{table:fdb15} at 0.01.
On interruptions, ATD reaches 0.81 Respond, outperforming MOSS-Live-1.1, Gemini 3.1 Live, and Realtime-Venus-Audio.
Compared with Qwen-Audio-3.1-Realtime, ATD trails slightly on interruption Respond and non-interruption Resume, but triggers fewer false responses on third-person and background speech.

\begin{table}[!ht]
  \centering
  \caption{\textbf{Full-Duplex-Bench v1.5.} Benchmark judge Respond (Resp.) and Resume (Res., distinct from ATD's \emph{resumed} event) rates. The middle block lists published baselines (``via'' marks scores measured by a third party), and the bottom block lists commercial API baselines evaluated by us (Appendix~\ref{app:protocol}). $^{\S}$Excludes one failed API call. \textbf{Bold}: best per column.}
  \label{table:fdb15}
  \footnotesize
  \setlength{\tabcolsep}{3.8pt}
  \renewcommand{\arraystretch}{1.12}
  \begin{tabular}{@{}lcccccccc@{}}
    \toprule
    \multirow{2}{*}{\textbf{System}} & \multicolumn{2}{c}{\textbf{Interruption}} & \multicolumn{2}{c}{\textbf{Backchannel}} & \multicolumn{2}{c}{\textbf{Third-person}} & \multicolumn{2}{c}{\textbf{Background}} \\
    \cmidrule(lr){2-3}\cmidrule(lr){4-5}\cmidrule(lr){6-7}\cmidrule(lr){8-9}
    & Resp.\,$\uparrow$ & Res.\,$\downarrow$ & Resp.\,$\downarrow$ & Res.\,$\uparrow$ & Resp.\,$\downarrow$ & Res.\,$\uparrow$ & Resp.\,$\downarrow$ & Res.\,$\uparrow$ \\
    \midrule
    \textbf{Fish Audio ATD} cascade & 0.81 & 0.13 & 0.04 & 0.94 & \textbf{0.01} & 0.95 & 0.11 & 0.86 \\
    \midrule
    Gemini 3.1 Live~(via~\citealp{bai2026joyaitalker}) & 0.77 & 0.20 & 0.02 & 0.95 & 0.27 & 0.66 & 0.28 & 0.66 \\
    Realtime-Venus-Audio~\citep{venus2026realtimevenus} & 0.75 & 0.23 & \textbf{0.00} & \textbf{0.97} & 0.11 & 0.88 & 0.11 & 0.86 \\
    Qwen-Audio-3.1-Realtime~\citep{bao2026qwenaudio31} & 0.85 & 0.13 & 0.03 & \textbf{0.97} & 0.03 & \textbf{0.96} & 0.13 & \textbf{0.87} \\
    GPT-Realtime-2~(via~\citealp{bao2026qwenaudio31}) & 0.84 & 0.07 & 0.02 & 0.92 & 0.60 & 0.13 & 0.72 & 0.12 \\
    \midrule
    GPT-Realtime 2.1~\citep{openai2026gptrealtime21} & 0.83 & 0.06 & 0.04 & 0.81 & 0.78 & 0.05 & 0.82 & 0.07 \\
    Higgs Realtime 1.5~\citep{boson2026higgsrealtime15} & 0.86 & 0.09 & \textbf{0.00} & \textbf{0.97} & 0.44 & 0.47 & 0.65 & 0.31 \\
    MOSS-Live-1.1~\citep{openmoss2026mosslive} & 0.79 & 0.15 & 0.04 & 0.88 & \textbf{0.01}\rlap{$^{\S}$} & 0.85\rlap{$^{\S}$} & \textbf{0.04} & 0.74 \\
    Gemini 4 Live~\citep{li2026gemini4live} & \textbf{0.90} & \textbf{0.05} & 0.03 & 0.84 & 0.63 & 0.24 & 0.82 & 0.07 \\
    \bottomrule
  \end{tabular}
\end{table}

\begin{table}[!t]
  \centering
  \caption{\textbf{Full-Duplex-Bench v1.0.} Take-over rate (TOR), backchannel frequency (Freq, in $\text{s}^{-1}$), Jensen--Shannon distance (JSD) to the human backchannel timing distribution, and response latency (Lat.). The optional semantic-judge column is omitted. The middle block lists published baselines and official repository scores (``via'' marks scores measured by a third party), and the bottom block lists commercial API baselines evaluated by us over WebSocket APIs, with latencies at the two-decimal precision of their logs (Appendix~\ref{app:protocol}). \textbf{Bold}: best per directional column.}
  \label{table:fdb10}
  \footnotesize
  \setlength{\tabcolsep}{2.5pt}
  \renewcommand{\arraystretch}{1.06}
  \begin{tabular}{@{}lccccccccc@{}}
    \toprule
    \multirow{2}{*}{\textbf{System}} & \multicolumn{2}{c}{\textbf{Pause TOR} $\downarrow$} & \multicolumn{3}{c}{\textbf{Backchannel}} & \multicolumn{2}{c}{\textbf{Turn-taking}} & \multicolumn{2}{c}{\textbf{Interruption}} \\
    \cmidrule(lr){2-3}\cmidrule(lr){4-6}\cmidrule(lr){7-8}\cmidrule(lr){9-10}
    & Synthetic & Real & TOR $\downarrow$ & Freq & JSD $\downarrow$ & TOR $\uparrow$ & Lat.\,(s) $\downarrow$ & TOR $\uparrow$ & Lat.\,(s) $\downarrow$ \\
    \midrule
    \textbf{Fish Audio ATD} cascade & 0.036 & 0.111 & 0.018 & 0.000 & 0.996 & 0.992 & 1.133 & 0.995 & 0.939 \\
    \midrule
    PersonaPlex~\citep{roy2026personaplex} & 0.358 & 0.431 & 0.273 & 0.042 & \textbf{0.662} & 0.908 & \textbf{0.170} & 0.950 & \textbf{0.240} \\
    DuplexCascade~\citep{yang2026duplexcascade} & 0.058 & 0.222 & 0.218 & 0.009 & 0.949 & 0.832 & 1.724 & 0.955 & 1.225 \\
    GPT-Realtime~(via~\citealp{lin2026fullduplexbenchrepo}) & 0.010 & 0.120 & \textbf{0.000} & 0.007 & 0.980 & \textbf{1.000} & 1.470 & 0.970 & 1.500 \\
    Gemini 3.1 Flash Live~(via~\citealp{lin2026fullduplexbenchrepo}) & 0.022 & 0.153 & 0.727 & 0.044 & 0.807 & \textbf{1.000} & 0.567 & \textbf{1.000} & 0.337 \\
    \midrule
    GPT-Realtime 2.1~\citep{openai2026gptrealtime21} & \textbf{0.007} & \textbf{0.014} & \textbf{0.000} & 0.001 & 0.993 & \textbf{1.000} & 1.14 & \textbf{1.000} & 0.96 \\
    Higgs Realtime 1.5~\citep{boson2026higgsrealtime15} & 0.109 & 0.338 & 0.091 & 0.021 & 0.910 & 0.790 & 0.35 & 0.925 & 0.49 \\
    MOSS-Live-1.1~\citep{openmoss2026mosslive} & 0.029 & 0.065 & 0.018 & 0.018 & 0.914 & 0.824 & 1.74 & 0.975 & 1.76 \\
    Gemini 4 Live~\citep{li2026gemini4live} & 0.022 & 0.185 & 0.055 & 0.011 & 0.940 & 0.992 & 0.73 & \textbf{1.000} & 0.76 \\
    \bottomrule
  \end{tabular}
\end{table}

Full-Duplex-Bench v1.0 evaluates take-over rate (TOR, the share of trials where the agent speaks after the prompt event), backchannel frequency and timing distance, and response latency across synthetic pauses, real pauses, backchannels, turn-taking, and interruptions (Table~\ref{table:fdb10}).
On pause and backchannel control, the ATD cascade keeps TOR low across synthetic pauses at 0.036, real pauses at 0.111, and backchannels at 0.018.
This improves sharply over PersonaPlex, DuplexCascade, and Higgs Realtime 1.5, beats Gemini 4 Live on real pauses and backchannels, and avoids the high backchannel take-over of Gemini 3.1 Flash Live~\citep{deepmind2026gemini31flashaudio}.
ATD also reaches 0.992 turn-taking TOR at 1.133\,s and 0.995 interruption TOR at 0.939\,s, replying faster than DuplexCascade, MOSS-Live-1.1, GPT-Realtime, and GPT-Realtime 2.1 while trailing GPT-Realtime 2.1 on TOR, with commercial API latencies reflecting public WebSocket round-trip time (Appendix~\ref{app:protocol}).
PersonaPlex, Higgs Realtime 1.5, Gemini 3.1 Flash Live, and Gemini 4 Live achieve lower reply latency, but each cuts in more often than ATD during pauses or backchannels.
Finally, backchannel frequency rounds to zero because our cascade listens silently rather than generating spoken assistant backchannels.

\subsection{Turn-Taking on Cekura turn-bench}\label{sec:eval-turnbench}

\begin{table}[!b]
  \centering
  \caption{\textbf{Cekura turn-bench public set, quiet condition.} Pause handling, turn taking, and overall are in \%. The bottom block lists published scores from \citet{cekura2026turnbench}, showing the top five ranked voice agents, GPT-Realtime 2.1, and Higgs Realtime, ordered by overall score. Latencies reflect differing hosting paths. \textbf{Bold}: best per column.}
  \label{table:turnbench}
  \footnotesize
  \setlength{\tabcolsep}{10pt}
  \renewcommand{\arraystretch}{1.08}
  \begin{tabular}{@{}lcccc@{}}
    \toprule
    \multirow{2}{*}{\textbf{System}} & \textbf{Pause} & \textbf{Turn} & \multirow{2}{*}{\textbf{Overall} $\uparrow$} & \textbf{Latency} \\
    & \textbf{handling} $\uparrow$ & \textbf{taking} $\uparrow$ & & \textbf{p50} (ms) $\downarrow$ \\
    \midrule
    \textbf{Fish Audio ATD} cascade & 78.6 & \textbf{100.0} & 89.3 & 1,068 \\
    \midrule
    Synthesia Express-Live~\citep{synthesia2026expresslive} & \textbf{89.3} & 99.0 & \textbf{94.1} & 1,114 \\
    GPT-Live 1~\citep{openai2026gptlive1} & 83.3 & 95.8 & 89.6 & 1,214 \\
    Gemini 3.1 Flash Live~\citep{deepmind2026gemini31flashaudio} & 59.5 & 97.8 & 78.7 & 1,254 \\
    Amazon Nova 2 Sonic~\citep{poccia2025nova2sonic} & 55.0 & \textbf{100.0} & 77.5 & 1,178 \\
    Gemini 3.8 Live Ext.\ Thinking~\citep{deepmind2026gemini38audio} & 71.4 & 81.3 & 76.3 & 1,303 \\
    GPT-Realtime 2.1~\citep{openai2026gptrealtime21} & 41.8 & \textbf{100.0} & 70.9 & 1,210 \\
    Higgs Realtime~\citep{boson2026higgsrealtime} & 9.5 & \textbf{100.0} & 54.8 & \textbf{865} \\
    \bottomrule
  \end{tabular}
\end{table}

We evaluate our cascaded voice agent on Cekura turn-bench~\citep{cekura2026turnbench}, which evaluates pause handling and reply timing on scripted customer-service calls spanning spelling, digits, and lookup pauses across deterministic telephone, noise, reverberation, and dropout conditions (Appendix~\ref{app:protocol}).
Cekura turn-bench is distinct from the TurnBench benchmark of \citet{jiang2026turnbench} on recorded human conversations, sharing only TurnBench's published end-of-turn scoring script.
On the public end-of-turn set, it reports pause handling as one minus the false-alarm rate, turn taking as turn-end recall, their unweighted mean as the overall score, and median reply onset after the true turn end.
In the quiet condition, the ATD cascade reaches 89.3\% overall at 1,068\,ms median reply onset (Table~\ref{table:turnbench}).
Among the ranked voice agents published by \citet{cekura2026turnbench}, ATD trails only Synthesia Express-Live at 94.1\% and GPT-Live 1 at 89.6\% on overall score while responding faster than both, and outperforms Gemini 3.1 Flash Live, Amazon Nova 2 Sonic, and GPT-Realtime 2.1 on both accuracy and latency.
Higgs Realtime replies faster, but cuts in on most mid-turn pauses and drops to 54.8\% overall.

Table~\ref{table:turnbench-conds} breaks down our cascade across all six line conditions.
Overall score stays between 86.3\% and 91.7\% with an 88.5\% six-condition mean, median reply onset from 1,061 to 1,113\,ms, and a 73.4\% mean under \emph{strict pause}, which counts delayed replies overlapping caller resumption as false alarms.
Pause handling stays between 72.6\% and 83.3\% across all six conditions, whereas turn taking reaches 100.0\% in four conditions and dips only under 20\,dB and 10\,dB noise.
Across narrowband telephone audio, background noise, reverberation, and packet dropouts, both accuracy and reply latency remain close to the quiet baseline, demonstrating strong robustness to degraded call channels.

\begin{table}[!ht]
  \centering
  \caption{\textbf{ATD cascade across all six Cekura turn-bench line conditions.} All rate columns are in \%. \textbf{Strict pause} reclassifies any pause with a late agent reply after caller resumption as a false alarm (Appendix~\ref{app:protocol}). No external baselines appear because \citet{cekura2026turnbench} publishes public-set scores only for the quiet condition.}
  \label{table:turnbench-conds}
  \footnotesize
  \setlength{\tabcolsep}{7pt}
  \renewcommand{\arraystretch}{1.14}
  \begin{tabular}{@{}lccccc@{}}
    \toprule
    \multirow{2}{*}{\textbf{Line condition}} & \textbf{Pause} & \textbf{Strict} & \textbf{Turn} & \multirow{2}{*}{\textbf{Overall} $\uparrow$} & \textbf{Latency} \\
    & \textbf{handling} $\uparrow$ & \textbf{pause} $\uparrow$ & \textbf{taking} $\uparrow$ & & \textbf{p50} (ms) $\downarrow$ \\
    \midrule
    Quiet & 78.6 & 70.2 & 100.0 & 89.3 & 1,068 \\
    Telephone & 83.3 & 77.4 & 100.0 & 91.7 & 1,061 \\
    Noise (20\,dB) & 79.8 & 75.0 & 95.8 & 87.8 & 1,070 \\
    Noise (10\,dB) & 82.1 & 78.6 & 95.8 & 89.0 & 1,090 \\
    Reverb & 73.8 & 67.9 & 100.0 & 86.9 & 1,113 \\
    Dropouts & 72.6 & 71.4 & 100.0 & 86.3 & 1,090 \\
    \midrule
    \textbf{Six-condition mean} & 78.4 & 73.4 & 98.6 & 88.5 & 1,082 \\
    \bottomrule
  \end{tabular}
\end{table}

\subsection{Robustness to Background Sound}\label{sec:eval-robustness}

To isolate ATD's noise robustness across a wide sweep of continuous background sound, we use the detector-only closed-loop replay protocol of Section~\ref{sec:eval-setup} on a 3.1-hour internal conversational evaluation set (Appendix~\ref{app:protocol}).
We mix continuous background audio from four CHiME-3 acoustic scenes~\citep{barker2015chime3}, eight EigenScape acoustic scenes~\citep{green2017eigenscape}, a single competing talker, or music from MTG-Jamendo~\citep{bogdanov2019mtgjamendo} into the user channel across six signal-to-noise ratios (SNRs) from $+20$\,dB down to $-10$\,dB and two absolute levels in decibels relative to full scale (dBFS).
Without background sound, the deployed decode chain misses 11.7\% of reference turn ends (Table~\ref{table:noise}).
This clean miss rate is higher than in Table~\ref{table:events} because this 3.1-hour set spans multiple languages, runs with closed-loop state feedback, and requires emitting \emph{end of turn} before the user speaks again rather than matching within an open-loop tolerance window.
Down to $0$\,dB, where background noise matches active speech in power, miss rates stay close to the clean baseline across all four background types.
Even in the extreme negative-SNR regime down to $-10$\,dB, ATD remains resilient, showing minimal degradation under a continuous competing talker and still catching the majority of turn ends in loud music and broadband acoustic scenes.

\begin{table}[!ht]
  \centering
  \caption{\textbf{Missed turn ends under background sound.} All entries are in \% ($\downarrow$), measuring the share of reference turn ends with no \emph{end of turn} emitted before the user speaks again in closed-loop replay. CHiME-3 and EigenScape rows report pooled averages across their four and eight scene classes, respectively.}
  \label{table:noise}
  \small
  \setlength{\tabcolsep}{3.6pt}
  \renewcommand{\arraystretch}{1.12}
  \begin{tabular}{@{}lccccccccc@{}}
    \toprule
    \multirow{2}{*}{\textbf{Background}} & \multirow{2}{*}{\textbf{Clean}} & \multicolumn{6}{c}{\textbf{SNR} (dB)} & \multicolumn{2}{c}{\textbf{Level} (dBFS)} \\
    \cmidrule(lr){3-8}\cmidrule(lr){9-10}
    & & $+20$ & $+10$ & $+5$ & $0$ & $-5$ & $-10$ & $-20$ & $-15$ \\
    \midrule
    CHiME-3 scenes (4 classes) & 11.7 & 13.1 & 13.3 & 14.8 & 18.1 & 26.7 & 44.7 & 26.9 & 41.6 \\
    EigenScape scenes (8 classes) & 11.7 & 12.4 & 13.1 & 14.0 & 16.8 & 23.4 & 38.9 & 23.7 & 35.7 \\
    Continuous talker & 11.7 & 12.4 & 13.1 & 12.7 & 13.6 & 15.1 & 17.6 & 14.8 & 17.5 \\
    Music (MTG-Jamendo) & 11.7 & 13.2 & 12.8 & 13.3 & 16.3 & 20.5 & 30.8 & 21.0 & 33.0 \\
    \bottomrule
  \end{tabular}
\end{table}

\FloatBarrier
\setlength{\textfloatsep}{20pt plus 2pt minus 4pt}
\setlength{\intextsep}{12pt plus 2pt minus 2pt}
\setlength{\abovecaptionskip}{10pt}
\setlength{\belowcaptionskip}{0pt}

\section{Conclusion}\label{sec:conclusion}

In this report, we present Fish~Audio~Automatic~Turn~Detection (ATD), an open-weight multilingual streaming turn detector designed to drop cleanly into modular voice-agent pipelines.
Taking only the user's audio stream and a binary per-chunk assistant-state token, ATD processes causal 320\,ms chunks in a single non-autoregressive forward pass without feeding back previous predictions within a context (Section~\ref{sec:architecture}).
Its explicit turn-token formulation separates revocable \emph{eager end of turn} from its cancellation \emph{resumed} and from committed \emph{end of turn} to enable speculative reply drafting, distinguishes \emph{backchannel} from \emph{turn taken} during assistant playback, and isolates non-user interference in a dedicated \emph{third party} background token.

For deployment, our multi-session serving engine and client decode chain serve ATD at 7.5\,ms median per-chunk latency for a single session and 53.3\,ms p99 latency across 640 concurrent real-time sessions under sustained load on one NVIDIA H200 (Section~\ref{sec:inference}).
Across standalone evaluations, ATD generalizes across ten languages and remains resilient under loud competing speech, music, and ambient noise (Section~\ref{sec:evaluation}).
Paired with semantic pause verification in a cascaded voice agent, it combines responsive barge-in handling with strong pause, backchannel, and background-speech filtering across Full-Duplex-Bench and Cekura turn-bench.

We hope Fish~Audio~ATD serves as an open foundation for turn-taking in voice agents.

\section{Authors}

\subsection*{Core Contributors}

The core contributors are listed in alphabetical order by last name:\nopagebreak\\[0.4em]
Yifan Cheng, Shijia Liao, Jiahua Liu, Qingzheng Wang, Chang Zeng, Haoyang Zhang, Xiangyu Zhang

\subsection*{Contributors}

The contributors are listed in alphabetical order by last name:\nopagebreak\\[0.4em]
Xin Chen, Zeyuan Cui, Tianyi Guan, Shidong Li, Tianyu Li, Songting Liu, Gangin Park, Xuehao Yang

For correspondence, please contact \texttt{oss@fish.audio}.

{\raggedright
\bibliography{atd/atd}
\bibliographystyle{colm2024_conference}
\par}

\clearpage
\appendix

\section{Turn and State Token Reference}\label{app:tokens}

Table~\ref{table:tokens} summarizes the eleven single-entry turn and state tokens added to the backbone vocabulary alongside the audio-start and audio-end control tokens (Section~\ref{sec:backbone}).

\begin{table}[htbp]
  \centering
  \caption{\textbf{ATD turn and state tokens.} \textbf{Meaning} defines the conversational event or state each token represents. \textbf{Agent action} states the intended voice-agent behavior upon emission (Section~\ref{sec:architecture}), with client-side decoding and action handling described in Section~\ref{sec:inference-client}. Input tokens are never emitted and trigger no action.}
  \label{table:tokens}
  \footnotesize
  \setlength{\tabcolsep}{6pt}
  \renewcommand{\arraystretch}{1.08}
  \begin{tabular}{@{}l p{0.44\textwidth} p{0.25\textwidth}@{}}
    \toprule
    \textbf{Token} & \textbf{Meaning} & \textbf{Agent action} \tabularnewline
    \midrule
    \multicolumn{3}{@{}l}{\textit{Background tokens}} \tabularnewline
    \addlinespace[2pt]
    \dtok{<|background_user_silent|>} &
      \raggedright User is silent. &
      \raggedright None. \tabularnewline
    \addlinespace[3pt]
    \dtok{<|background_user_speak|>} &
      \raggedright User is speaking. &
      \raggedright None. \tabularnewline
    \addlinespace[3pt]
    \dtok{<|background_third_party|>} &
      \raggedright Non-user speech or interfering sound while the user is silent. &
      \raggedright None. \tabularnewline
    \addlinespace[2pt]
    \midrule
    \multicolumn{3}{@{}l}{\textit{Event tokens}} \tabularnewline
    \addlinespace[2pt]
    \dtok{<|user_turn_taken|>} &
      \raggedright User starts a turn with speech carrying semantic content under any assistant state, or with a contentless utterance while the assistant is \emph{idle}. &
      \raggedright Stop playback, cancel any draft reply, and open the user segment. \tabularnewline
    \addlinespace[3pt]
    \dtok{<|user_backchannel|>} &
      \raggedright Brief contentless user utterance such as an acknowledgment, filler, or laugh while the assistant is \emph{playing}. &
      \raggedright Continue playback without interrupting while \emph{playing}, or handle as \emph{turn taken} if emitted while \emph{idle}. \tabularnewline
    \addlinespace[3pt]
    \dtok{<|user_turn_end_eager|>} &
      \raggedright User pauses after a semantically complete utterance. &
      \raggedright Close the user segment and speculatively draft a reply. \tabularnewline
    \addlinespace[3pt]
    \dtok{<|user_turn_resumed|>} &
      \raggedright User resumes speaking after an \emph{eager end of turn} before the turn is committed. &
      \raggedright Discard the draft, reopen the user segment, and roll back the reply model state. \tabularnewline
    \addlinespace[3pt]
    \dtok{<|user_turn_end|>} &
      \raggedright User turn is committed after a pause. &
      \raggedright Commit the turn and play the reply. \tabularnewline
    \addlinespace[2pt]
    \midrule
    \multicolumn{3}{@{}l}{\textit{Input tokens}} \tabularnewline
    \addlinespace[2pt]
    \dtok{<|asst_playing|>} &
      \raggedright Assistant reply in progress, from first played audio to final audio including brief intra-reply pauses. &
      \raggedright -- \tabularnewline
    \addlinespace[3pt]
    \dtok{<|asst_idle|>} &
      \raggedright No assistant reply in progress. &
      \raggedright -- \tabularnewline
    \addlinespace[3pt]
    \dtok{<|turn_slot|>} &
      \raggedright Fixed placeholder in the turn slot on every chunk after the first. The first chunk instead starts with the initial background token. &
      \raggedright -- \tabularnewline
    \bottomrule
  \end{tabular}
\end{table}

\FloatBarrier
\section{Evaluation Details}\label{app:protocol}

\textbf{Standalone detector.}
The standalone detector evaluations in Sections~\ref{sec:eval-events} and~\ref{sec:eval-robustness} evaluate ATD in BF16 precision.

\textbf{Cascaded voice agent.}
Across both Full-Duplex-Bench and Cekura turn-bench, our cascade runs locally with identical model and turn-taking settings, opening every session with the silent preroll of Section~\ref{sec:inference-sessions}.
Full-Duplex-Bench uses a single task-neutral spoken-assistant prompt, whereas Cekura turn-bench uses the scenario prompts supplied by the benchmark harness.
Each evaluation stream uses three NVIDIA H200 GPUs: one shared H200 for the ATD serving engine, one dedicated H200 serving Realtime1-Mini-Thinker for both reply generation and semantic pause verification, and one dedicated H200 for production Fish Audio Drama 3.
Whenever a reply starts, either speculatively on \emph{eager end of turn} or directly on \emph{end of turn}, the cascade launches two concurrent requests on Realtime1-Mini-Thinker: a spoken reply stream and a standalone zero-temperature semantic pause verification pass.
When the turn commits, if this verification pass judges the utterance complete, the agent plays the reply once brief post-speech silence is confirmed.
If the verification pass instead judges the utterance incomplete, the agent holds playback over an extended silence window while keeping the assistant state at \dtok{<|asst_idle|>}.
If silence persists across that window, the agent plays the reply.
If the user instead resumes speaking, it discards the unplayed reply and appends the new speech to the same user turn.
When the user barges in during playback, ATD often emits \emph{user speaking} on the opening one or two chunks before enough lexical content arrives to emit \emph{turn taken}.
To avoid clipping those opening words, the bridge starts the new user audio segment from the first contiguous \emph{user speaking} chunk rather than from the \emph{turn taken} chunk, while excluding \emph{third party} chunks.

\textbf{Full-Duplex-Bench.}
Both our cascade and the four commercial API baselines we evaluated (bottom rows of Tables~\ref{table:fdb15} and~\ref{table:fdb10}) use a 20\,ms real-time streaming client with aligned two-channel recording.
We score v1.5 with the benchmark's official \texttt{gpt-4o-2024-08-06} judge and v1.0 with its official timing and TOR pipeline without the optional semantic judge.
GPT-Realtime 2.1~\citep{openai2026gptrealtime21}, Higgs Realtime 1.5 with reasoning disabled~\citep{boson2026higgsrealtime15}, MOSS-Live-1.1~\citep{openmoss2026mosslive}, and Gemini 4 Live in default fast mode~\citep{li2026gemini4live} are evaluated over their public WebSocket APIs with default turn-detection settings and therefore include network round-trip time, whereas our cascade and published local model baselines run without wide-area network latency.
The published Gemini 3.1 Flash Live row in Table~\ref{table:fdb10} corresponds to the minimal-thinking configuration in the official repository, and the PersonaPlex row reports the released checkpoint from \citet{roy2026personaplex}.
On v1.5 third-person, one failed MOSS-Live-1.1 API call is excluded.

\textbf{Cekura turn-bench.}
We apply the benchmark's open-source degradation pipeline~\citep{cekura2026turnbench} to the public end-of-turn set to construct all six deterministic line conditions: quiet, narrowband telephone (8\,kHz G.711 $\mu$-law round trip), additive background noise at 20\,dB and 10\,dB SNR, far-field room reverberation, and periodic 60\,ms packet dropouts every 500\,ms.
Because \citet{cekura2026turnbench} evaluates six-condition external rankings on an unreleased private set and publishes public-set scores only in quiet, Table~\ref{table:turnbench} compares against external baselines in quiet while Table~\ref{table:turnbench-conds} reports our cascade across all six conditions on the public set.
On these end-of-turn calls, the benchmark's standard scorer~\citep{jiang2026turnbench} credits a mid-turn pause whenever no agent speech starts before the caller resumes, even if a delayed reply overlaps the caller's continuation.
The \emph{strict pause} column in Table~\ref{table:turnbench-conds} instead counts such late replies as false alarms.

\textbf{Background sound.}
Section~\ref{sec:eval-robustness} replays a 3.1-hour internal conversational evaluation set through ATD coupled with a deterministic playback-state simulator rather than a live audio language model and TTS cascade, keeping reply timing identical and reproducible across every noise source and level.
On each 320\,ms chunk, the simulator feeds its current \emph{idle} or \emph{playing} state into ATD alongside the mixed user audio.
When the deployed decode chain emits \emph{end of turn}, the simulator switches to \emph{playing} after a deterministically seeded reply delay for a deterministically seeded reply duration drawn from empirical assistant reply distributions.
During \emph{playing}, \emph{turn taken} immediately returns the state to \emph{idle}, whereas \emph{backchannel} and \emph{third party} leave playback uninterrupted.
Background audio is mixed continuously as 16\,kHz mono streams into the user channel at the six SNR and two absolute dBFS levels listed in Table~\ref{table:noise}, where SNR scales full-track background root-mean-square (RMS) amplitude relative to active user speech RMS over voice-activity-detected segments and clamps mixed samples to $[-1, 1]$.
Specifically, CHiME-3~\citep{barker2015chime3} uses channel~5 across its bus, caf\'e, pedestrian, and street recordings, EigenScape~\citep{green2017eigenscape} uses channel~0 (the omnidirectional W component) across its eight scene classes downsampled from 48\,kHz, and the continuous talker (held-out single-speaker speech disjoint from training) and MTG-Jamendo~\citep{bogdanov2019mtgjamendo} music tracks are likewise converted to 16\,kHz mono.

\end{document}